\documentclass{ifacconf}

\usepackage{placeins}
\usepackage{natbib}
\usepackage{amsmath}
\usepackage{amssymb}
\usepackage{graphicx}
\usepackage{siunitx}
\usepackage{booktabs}
\usepackage[dvipsnames]{xcolor}
\usepackage{multirow}
\usepackage[nolist,nohyperlinks]{acronym}
\usepackage{subcaption}
\usepackage[subtle]{savetrees}

\newif\ifmargincomments 
\margincommentstrue

\ifmargincomments

\else

\fi

\acrodef{PSO}[PSO]{Particle Swarm Optimization}
\acrodef{PDE}[PDE]{Partial Differential Equation}
\acrodef{DFN}[DFN]{Doyle--Fuller--Newman}
\acrodef{SSB}[SSB]{Solid-state Batterie}
\acrodef{SSE}[SSE]{Solid-state Electrolyte}

\begin{document}
\begin{frontmatter}
\title{
A Numerical-oriented Approximation for Integrated Solid Mechanics in Solid State Battery Modeling}




\author[First]{Maurizio Clemente} 
\author[First]{Faissal El Idrissi} 
\author[First]{Marcello Canova}

\address[First]{Center for Automotive Research, The Ohio State University, 930 Kinnear Road, 43212, Columbus, Ohio.\\ \{clemente.52, elidrissi.2, canova.1\}@osu.edu}

\maketitle

\begin{abstract}  

Mechanical effects play an important role in solid-state batteries, where lithiation-induced particle swelling can substantially alter local transport and stress fields.
Capturing these effects using a physics-based integrated formulation enables a unified description of the coupled interactions between the pressure applied at the electrode level and particle-scale lithiation and delithiation. 
The proposed approach combines spherical diffusion in the active particles, a small-strain, spherically symmetric elastic description of particle deformation and stress, and the representative volume element formulation to synthesize an overall electrode strain.
However, particle volume changes within the Fickian diffusion equation lead to a moving-boundary problem and to poorly conditioned algebraic equations.
To address this computational issue, this paper introduces a numerical-oriented approximation to preserve tractability, accounting for particle volume change in the solid-mechanics formulation while retaining a constant particle radius in the molar flux term of Fick's law. 
A 2C discharge was simulated in PyBaMM, incorporating the integrated lithiation-induced stress model.
The results show peak hydrostatic stresses of approximately 200 M$Pa$ in the positive and 500 M$Pa$ in the negative electrode, with corresponding surface displacements of 75 n$m$ and 177 n$m$, respectively.
Analyzing the effects of external pressure and C-rate on the electrodes reveals that the cathode response remains nearly insensitive to the investigated pressure range, while being more strongly influenced by C-rate. In contrast, the anode is significantly affected by externally applied pressure, 
except for low stack pressures, where the effect of C-rate is predominant.
Overall, the results are consistent with the literature and demonstrate a practical compromise between physical fidelity and numerical robustness, making the model suitable for large-scale simulation and design optimization of solid-state batteries.

\end{abstract}


\end{frontmatter}


\section{Introduction}\label{sec:introduction}

\begin{figure*}[t]
	\centering
\includegraphics[width=0.80\linewidth]{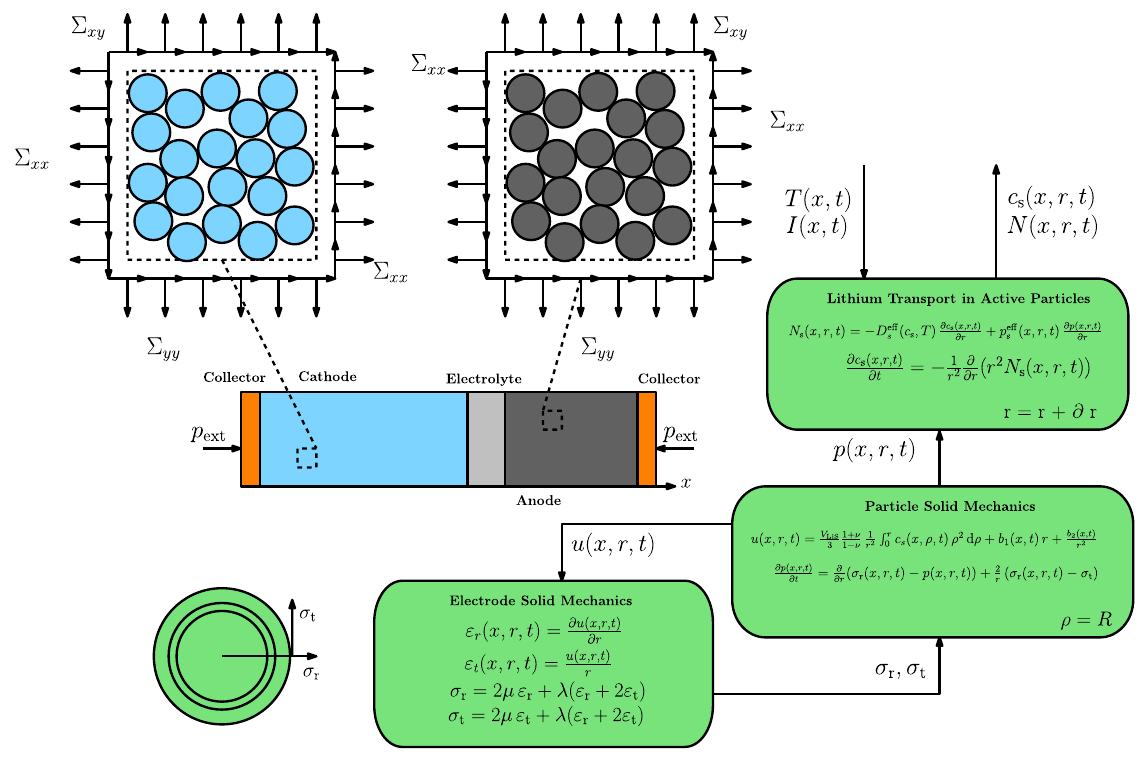}
    \vspace{-1em}
	\caption{Diagram of the proposed integrated solid-mechanics formulation, coupling particle pressure with the molar-flux and concentration equations. The molar-flux equation accounts for the varying particle radius, whereas the concentration is computed over a fixed integration radius to avoid a moving-boundary PDE. Particle displacement is transferred to the electrode-scale solid-mechanics equations, which return the radial and tangential stresses. These stresses are then fed back to the particle mechanics through the boundary conditions in \eqref{eq:p_rhs} and \eqref{eq:p_bc_surface}.}
	\label{fig:grab}
\end{figure*}

\vspace{-5pt}
Lithium ion batteries have become a cornerstone of modern energy systems, enabling a wide range of applications, from powering electrified vehicles to managing peak loads in industrial facilities, data centers and mitigating grid stress~\citep{Safari2026BatterySystemsDataCenters,Ngoy2025LIBsSustainableEnergy}.
The growing demand for safer, higher-performance batteries has fueled research into next-generation storage technologies, with \acp{SSB} emerging as one of the most promising alternatives to conventional systems.
From a safety perspective, the use of \acp{SSE}, which are inherently non-flammable, significantly reduces the risk of fire and thermal runaway~\citep{YaoHuangEtAl2016}.
In terms of performance, \acp{SSB} enable the use of lithium-metal anodes, yielding higher energy density compared with traditional graphite-based anodes~\citep{JanekZeier2016}.
However, the all-solid nature of these batteries renders them susceptible to mechanical degradation and makes them more sensitive than conventional liquid-based batteries to mechanical loads~\citep{HanLeeEtAl2021}.
In particular, lithium insertion and extraction induce volumetric changes in the active materials, which in turn generate mechanical stresses.
These stresses can accumulate within the particles and at their interfaces with the surrounding \ac{SSE}, eventually promoting fracture, pulverization, loss of interfacial contact, and partial isolation of the active material~\citep{Liu2024GrainLevelChemoMechanics}. 
As a result, electrochemical performance, durability, and effective material utilization may deteriorate, making the understanding and modeling of chemo-mechanical effects a key aspect of solid-state battery design.
While the proposed model does not resolve the detailed particles' geometry, it predicts concentration-induced stress evolution, including stress peaks at the particles surface, and captures the mechanical coupling between active material particles and the surrounding thick composite electrode.
Hence, this approximated model is particularly advantageous for design optimization, enabling efficient exploration of large design spaces while avoiding the prohibitive computational cost and convergence difficulties commonly associated with high-fidelity models.

\emph{Related Literature:}
Effect of deformation and mechanical stress on ionic transport and reaction kinetics has long been recognized in electro-chemo-mechanical formulations and identified the coupled influence of stress, transport, and interfacial morphology on concentration distributions and electro-chemical response~\citep{ChristensenNewman2006}.
Similar frameworks later analyzed ionic transport in crystal lattices~\citep{BucciChiang2016} and solid polymer electrolytes~\citep{GrazioliZadin2019}.
To describe the mechanical behavior of \ac{SSE}, Ganser \textit{et al.} further proposed a Helmholtz-energy-based theory that extends concentrated-solution transport to include elastic deformation, electrostatics, and species transport in a unified manner, and then specialized the formulation to binary solid electrolytes~\citep{GanserHildebrand2019}.
These contributions clearly established that mechanics is an active part of the transport and kinetic problem.
However, these approaches generally focus on particle-scale mechanics in isolation and pay less attention to the role of thick-electrode mechanics in setting the boundary conditions experienced by the particles. As a result, there remains a need for an integrated simulation framework that couples particle solid mechanics with the mechanical response of the surrounding electrode and accounts for the effect of electrode-level constraints, including externally applied pressure.

Furthermore, the available formulations remain either highly resolved and computationally demanding, or tailored to specific geometries and pressure-dependent micro-structural assumptions.
From a modeling standpoint, this gap is closely connected to the mathematical complexity of fully coupled diffusion--mechanics formulations.
In models that account explicitly for particle volume change within the transport problem, the resulting moving-boundary character typically requires implicit numerical solutions, increases computational cost, and complicates integration with established battery models. 
Although coordinate transformations such as the Landau transformation can recast the problem onto a fixed domain, they still introduce additional governing equations and do not fully remove the numerical burden~\citep{WebbChenMazumderCanova2022,Zhang2018ACCStress,Zhang2020BatteryAdaptiveObserver}.
These considerations motivate the development of approximations that retain the leading-order effects of lithiation-induced stress and externally applied pressure while remaining simple enough to be embedded in engineering battery models.



\emph{Statement of Contribution:}
This paper proposes the integrated formulation described in Fig.~\ref{fig:grab}, combining particle-scale solid mechanics with thick-electrode mechanics, so that the particle response is influenced not only by local lithiation but also by the boundary conditions imposed by the surrounding electrode.
In particular, instead of solving the fully coupled diffusion--mechanics problem, the proposed approach decouples particle volume change from Fick's law by assuming a constant particle radius in the flux computation.
This simplification avoids the moving-boundary problem and the associated poorly conditioned algebraic equations.
At the same time, it retains the mechanical coupling between the active particles and the surrounding electrode, thereby enabling an integrated description of the coupled electro--mechanical behavior while preserving a lower computational burden compared to conventional finite element formulations.




\emph{Organization:}
The remainder of this paper is organized as follows.
Section II presents the governing equations for solid mechanics and introduces the proposed approximation.
First, the equation modeling the lithium transport in the active material and the molar flux are presented.
Next, the conventional Doyle--Fuller--Newman model is modified to describe solid-state electrolytes and the electrode solid mechanics is introduced.
Section III displays the numerical results of the model and compares them against relevant examples from the literature.
Finally, Section IV concludes the paper and discusses future research directions.

\section{Model}\label{sec:model}

This section presents the cell model adopted in this study.
The electrochemical behavior is described starting from the \ac{DFN} model~\citep{DoyleFullerNewman1993,Thomas2002MathematicalModeling} implemented in PyBaMM~\citep{Sulzer2021PyBaMM}, whereby the electrodes are modeled as composite media consisting of active material and filler phases, with the active material represented as a collection of spherical particles.
The electrode is represented through a homogenized composite formulation, and therefore explicit grain-level features are not resolved.
Hence, the proposed framework should be regarded as an intermediate approach between conventional electrochemical P2D models and fully resolved high-fidelity electro-chemo-mechanical simulations.
Specifically, this formulation enables a dimensional reduction of the governing transport and reaction equations into a P2D model in the electrode-thickness coordinate $x$ and particle-radius coordinate $r$. 
By modifying the DFN formulation to represent thick composite \acp{SSE} and integrating a representative electrode mechanics description~\citep{WU2017360}, the proposed model links the mechanical stresses acting on the electrode, such as stack pressure, to the active particles and their (de-)intercalation behavior, thereby capturing their influence on concentration profiles.
Finally, the approximation introduced in the present paper avoids the moving-boundary problem and the associated poorly conditioned algebraic equations by accounting for variations in particle radius in the solid-mechanics formulation, while neglecting them in the molar flux term of Fick’s law.


\subsection{Lithium Transport in Active Particles}
Lithium intercalation in the active particles is modeled through a modified, pressure-dependent Fick's law for spherical diffusion in time $t$
\begin{equation}
\frac{\partial c_\mathrm{s}(x,r,t)}{\partial t} = -\frac{1}{r^2}\frac{\partial}{\partial r}\!\left(r^2 N_\mathrm{s}(x,r,t)\right),
\label{eq:cs_conservation}
\end{equation}
where $N_\mathrm{s}$ denotes the solid-phase molar flux including both the conventional concentration-driven contribution and an additional pressure-driven term~\citep{Song2013StressAssistedDiffusion}
\begin{equation}
N_\mathrm{s}(x,r,t) = -D_\mathrm{s}^{\mathrm{eff}}(c_\mathrm{s},T) \frac{\partial c_\mathrm{s}}{\partial r} + p_\mathrm{s}^{\mathrm{eff}}(x,r,t) \frac{\partial p(x,r,t)}{\partial r}.
\label{eq:solid_flux_pressure}
\end{equation}
Here, $D_\mathrm{s}^{\mathrm{eff}}$ is the effective solid diffusivity, which depends on concentration $c_\mathrm{s}$, temperature $T$.
The term $p_\mathrm{s}^{\mathrm{eff}}$ is a pressure-dependent effective solid diffusivity equal to
\begin{equation}
p_\mathrm{s}^{\mathrm{eff}}(x,r,t) = \psi(x,r,t) \,\, D_{\mathrm{LiS-S}},
\label{eq:peff}
\end{equation}
with
\begin{equation}
\psi(x,r,t) = \frac{c_\mathrm{s}(x,r,t) \; \; \Omega \left(c_\mathrm{s}(x,r,t),\,T(x,t)\right)}{RT}.
\label{eq:psi_def}
\end{equation}
The variable $\Omega$ is the concentration- and temperature-dependent partial molar volume, $R$ is the universal gas constant, $R_\mathrm{p}$ is the particle radius, $T$ is the temperature, and $D_{\mathrm{LiS-S}}$ is the solid binary diffusivity within the host material~\citep{ChristensenNewman2006}, a parameter quantifying the mobility of lithium when subject to chemo-thermo-mechanical gradients, effectively impacting the amount of lithium able to intercalate.
At the particle surface, the concentration boundary condition is enforced through the interfacial reaction current density $j$ whereas it is null at the center
\begin{equation}
\left.\frac{\partial c_\mathrm{s}}{\partial r}\right|_{r=R_\mathrm{p}}
=
-\frac{j(x,t)}{F},
\label{eq:cs_bc_surface}
\end{equation}
\begin{equation}
\left.\frac{\partial c_s}{\partial r}\right|_{r=0}=0,
\label{eq:cs_bc_center}
\end{equation}
where $F$ is Faraday's constant, and $j(x,t)$ denotes the interfacial reaction current density.

\subsection{Effects of the solid state electrolyte}

In a solid electrolyte, anion migration is absent because the anionic framework is fixed in the crystal lattice. 
Therefore, the electrolyte behaves as an ideal single-ion conductor, and the cation transference number is taken as $t_+ = 1$.
Moreover, since the medium is continuous and single-phase, the effects of porosity and tortuosity, significant in porous liquid-electrolyte models, are neglected.
Finally, by assuming a spatially uniform electrolyte lithium concentration, the contribution of mass-transfer polarization to the overall overpotential is negligible, as electrolyte transport dynamics are neglected.
Hence, the electrolyte Ohm's law becomes
\begin{equation}
\frac{i_e(x,t)}{\kappa^{\mathrm{eff}}(c_e(x,t))}
=
-\frac{\partial \phi_e(x,t)}{\partial x},
\label{eq:ohm_solid}
\end{equation}
where $i_e(x,t)$ is the electrolyte current density, $\kappa^{\mathrm{eff}}$ is the ionic conductivity, and $\phi_e(x,t)$ is the electrolyte potential.


\subsection{Mechanical Behavior}
At the particle scale, lithiation and delithiation induce volume changes in the active material, which generate radial $\sigma_\mathrm{r}$ and tangential $\sigma_\mathrm{t}$ stresses and the associated particle deformation. At the electrode scale, the surrounding composite structure imposes a mechanical constraint on the particles and transmits externally applied loads, such as stack pressure. As a result, the particle boundary conditions are governed not only by local intercalation-induced deformation, but also by the mechanical response of the surrounding electrode.
This effect is modeled through a small-strain, spherically symmetric linear-elastic formulation, while neglecting failure mechanisms such as cracking, decohesion, delamination, and interphase formation~\citep{BistriAfsharDiLeo2021}.
Assuming isotropic linear elasticity, the mechanical response is assumed to be fully reversible and is characterized by
\begin{equation}
\sigma_\mathrm{r} = 2 \mu \varepsilon_\mathrm{r} + \lambda (\varepsilon_\mathrm{r} + 2\varepsilon_\mathrm{t}),
\label{eq:sigma_r}
\end{equation}
\begin{equation}
\sigma_\mathrm{t} = 2 \mu \varepsilon_\mathrm{t} + \lambda (\varepsilon_\mathrm{r} + 2\varepsilon_\mathrm{t})
\label{eq:sigma_t}
\end{equation}
where $\varepsilon_\mathrm{r}$ and $\varepsilon_\mathrm{t}$ are the radial and tangential strains, 
\begin{equation}
\varepsilon_r(x,r,t)=\frac{\partial u(x,r,t)}{\partial r},
\qquad
\varepsilon_t(x,r,t)=\frac{u(x,r,t)}{r}
\label{eq:strains}
\end{equation}
respectively, $\mu$ is shear modulus and $\lambda$ is the first Lam\'e coefficient
\begin{equation}
\mu=\frac{E}{2(1+\nu)},
\qquad
\lambda=\frac{E\nu}{(1+\nu)(1-2\nu)}.
\label{eq:lame_coeffs}
\end{equation}

The evolution of the particle's temperature and concentration-dependent (thermodynamic) pressure field $p$ is governed by the local mechanical balance in spherical coordinates as
\begin{equation}
\frac{\partial p(x,r,t)}{\partial t}
=
\frac{\partial}{\partial r}\!\left(\sigma_\mathrm{r}(x,r,t)-p(x,r,t)\right)
+
\frac{2}{r}\left(\sigma_\mathrm{r}(x,r,t)-\sigma_\mathrm{t}\right).
\label{eq:p_rhs}
\end{equation}
At the particle surface and at its center, the corresponding boundary conditions on $p$ are imposed in Neumann form according to the mechanical balance of forces exchanged
\begin{equation}
\left.\frac{\partial p}{\partial r}\right|_{r=R_\mathrm{p}}
=
\sigma_\mathrm{r}(x,R_\mathrm{p},t)-p(x,R_\mathrm{p},t)+\sigma_{\mathrm{h}}(x,R_\mathrm{p},t),
\label{eq:p_bc_surface}
\end{equation}
\begin{equation}
\left.\frac{\partial p}{\partial r}\right|_{r=0}=0.
\label{eq:p_bc_center}
\end{equation}
Within a representative volume element homogenization framework, the hydrostatic stress $\sigma_{\mathrm{h}}$ mediates the mechanical interaction between the composite electrode and the active particles, linking the electrode deformation $\varepsilon_{\mathrm{c}}$ and the externally applied pressure $p_{\mathrm{ext}}$, according to
\begin{equation}
\sigma_{\mathrm{h}}(x,r,t)
=
\frac{E\,\varepsilon_c(x,r,t)}{3(1-2\nu)} + p_{\mathrm{ext}},
\label{eq:hp}
\end{equation}
where $E$ is the Young's modulus of the electrode material, $\nu$ is its Poisson's ratio, and $\varepsilon_\mathrm{c}$ is the composite electrode displacement
\begin{equation}
\varepsilon_\mathrm{e}(x,r,t)
=
\alpha\,\frac{u(x,r,t)+r}{r}.
\label{eq:eps_c}
\end{equation}

The radial displacement field $u(x,r,t)$ depends on the amount of lithium contained within the particle volume up to radius $r$, where $\rho$ denotes the radial integration variable.
In the most general case, the it can be written as
\begin{equation}
  \begin{aligned}
u(x,r,t)
=
\frac{\Omega}{3}\frac{1+\nu}{1-\nu}\,
\frac{1}{r^2}
\int_0^r c_s(x,\rho,t)\,\rho^2\,\mathrm{d}\rho
+
b_1(x,t)\,r
+
\frac{b_2(x,t)}{r^2}.
\label{eq:displacement_general}
 \end{aligned}
\end{equation}
where $b_1$ and $b_2$ are integration coefficients arising from the solution of the spherically symmetric elasticity problem.
The coefficient $b_1(x,t)$ is determined from the mechanical boundary condition at the particle surface, namely from the balance between the radial stress at $r=R_s$ and the externally applied particle pressure $p_{\mathrm{ext}}$ as
\begin{equation}
b_1(x,t)
=
\frac{-\sigma_\mathrm{r}(x,R_\mathrm{s},t)-p_{\mathrm{ext}}}{9K},
\label{eq:b1_def}
\end{equation}
where $\sigma_\mathrm{r}(x,R_\mathrm{s},t)$ is the radial stress evaluated at the particle surface and
\begin{equation}
K=\lambda+\frac{2}{3}\mu
\label{eq:bulk_modulus}
\end{equation}
is the bulk modulus of the active material.
Simultaneously, since the displacement and stress fields must remain finite at $r=0$, regularity at the center requires
\begin{equation}
b_2(x,t)=0.
\label{eq:b2_zero}
\end{equation}
Throughout this work, hydrostatic stress is defined as positive in tension, whereas thermodynamic particle pressure is positive in compression. Positive displacement denotes outward particle expansion.

\begin{figure}[t]
    \centering
    \begin{subfigure}[t]{0.24\textwidth}
        \includegraphics[width=\columnwidth]{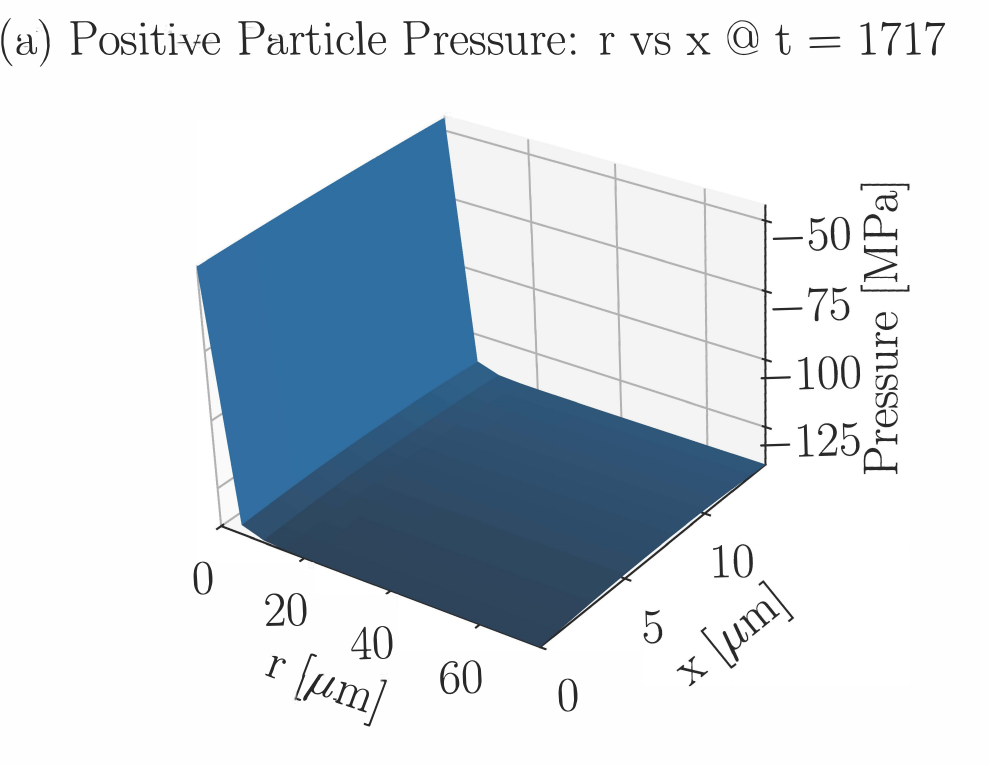}
    \end{subfigure}
    \begin{subfigure}[t]{0.24\textwidth}
        \includegraphics[width=\columnwidth]{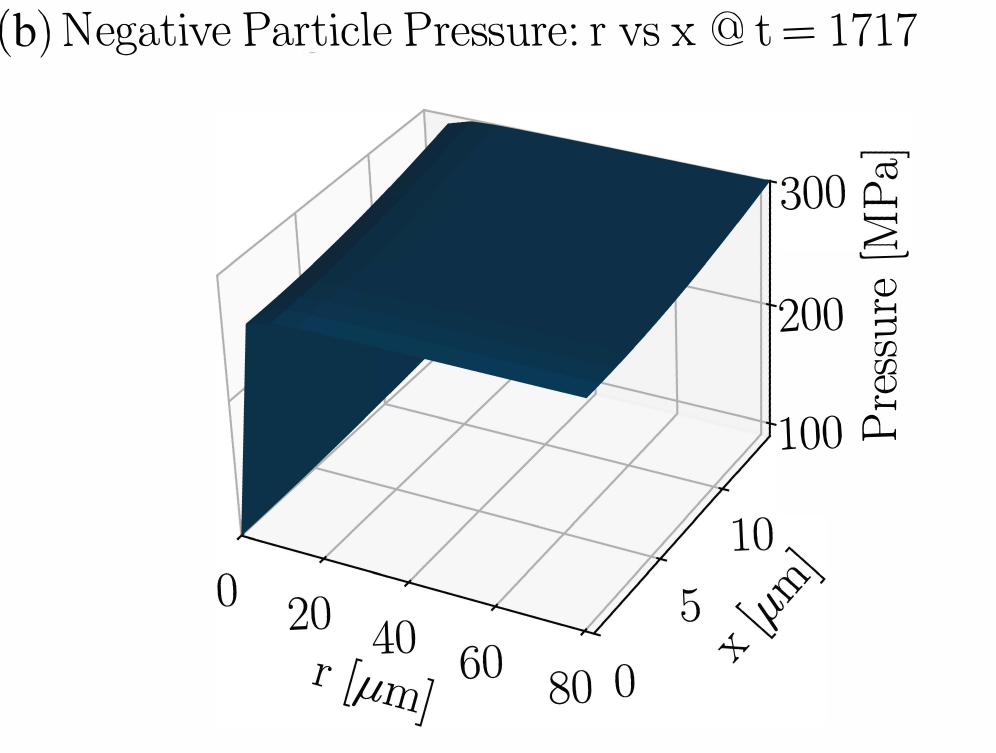}
        \vspace{0pt}
    \end{subfigure}
    \begin{subfigure}[b]{0.24\textwidth}
        \includegraphics[width=\columnwidth]{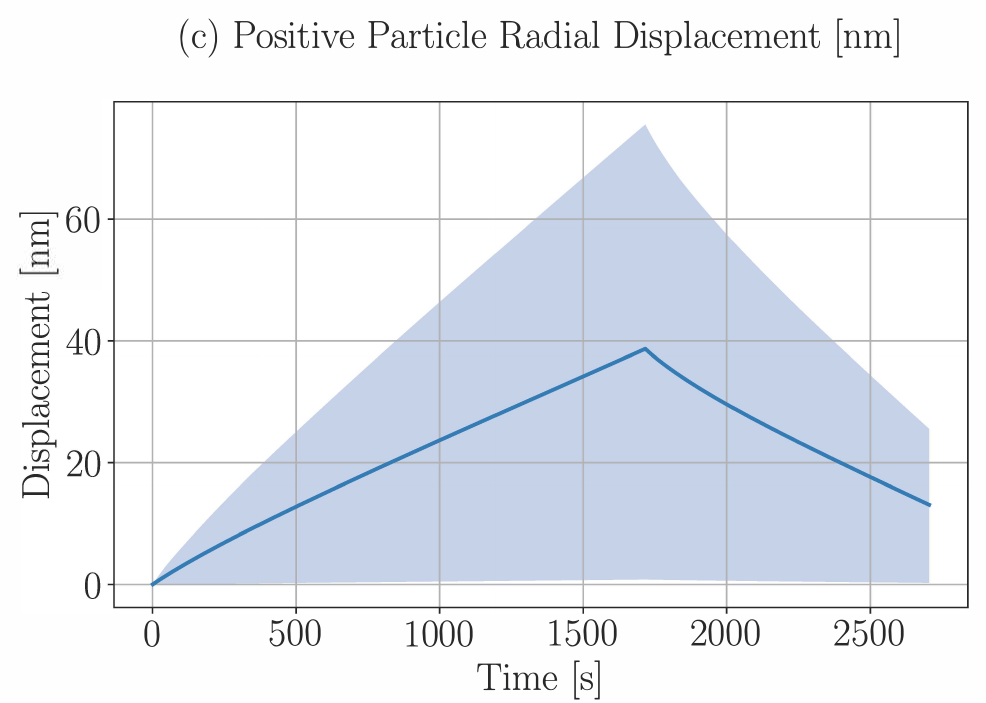}
    \end{subfigure}
    \begin{subfigure}[b]{0.24\textwidth}
        \includegraphics[width=\columnwidth]{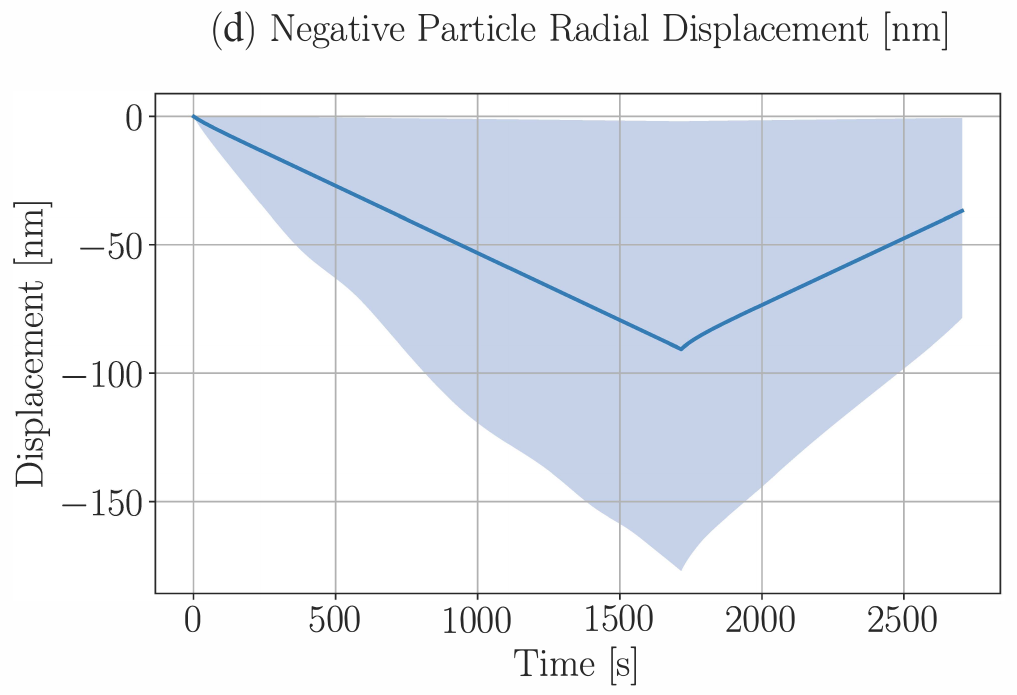}
    \end{subfigure}
    \vspace{0.2em}
    \begin{subfigure}[b]{0.24\textwidth}
        \centering
        \includegraphics[width=\columnwidth]{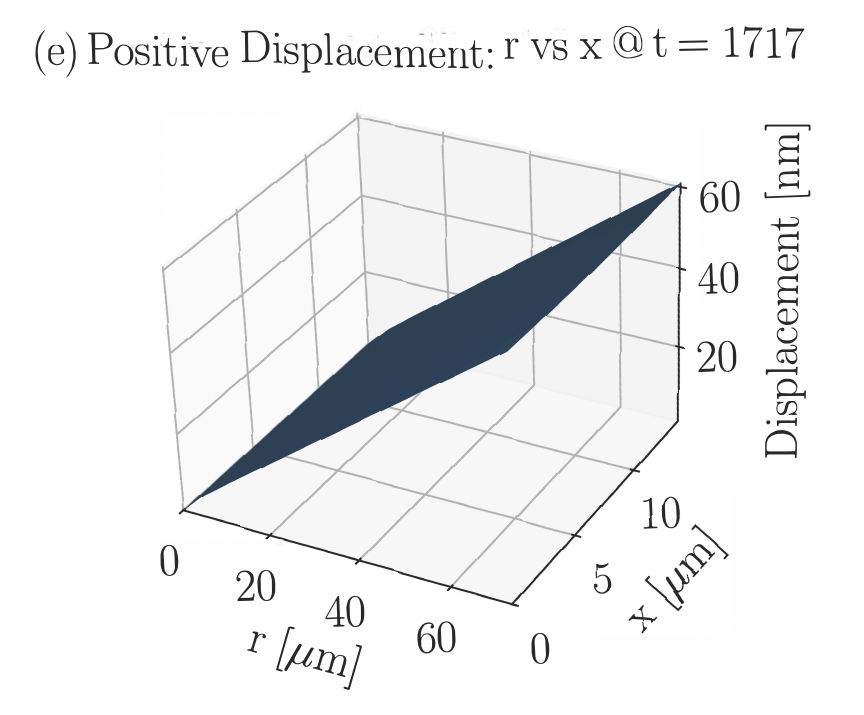}
    \end{subfigure}
    \begin{subfigure}[b]{0.24\textwidth}
        \centering
        \includegraphics[width=\columnwidth]{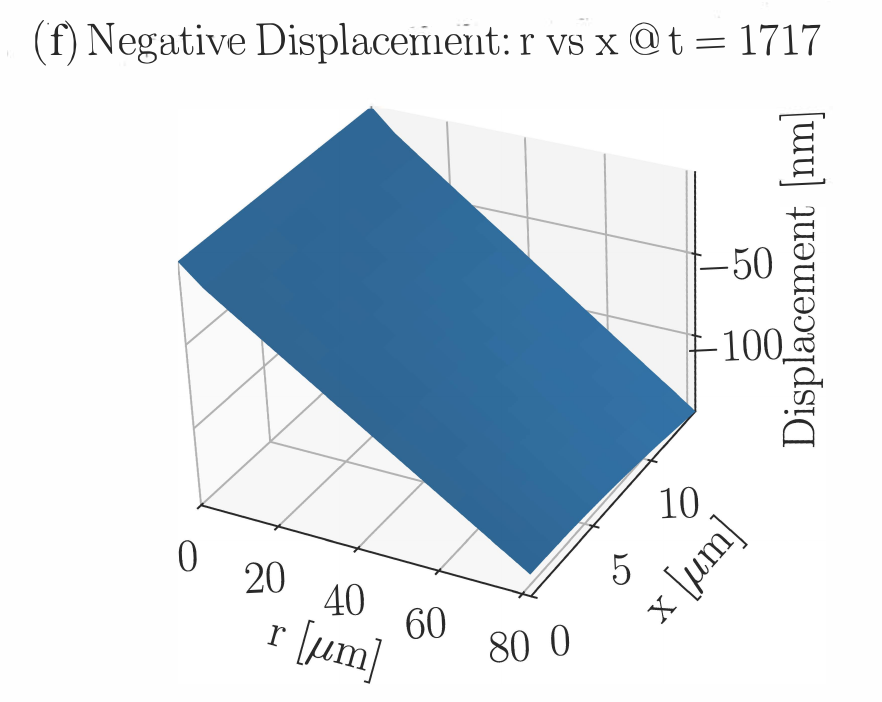}
    \end{subfigure}
    \vspace{-1em}
    \caption{
    Particle-scale responses during a 2C discharge followed by a 2C charge.
    (a–b) Particle thermodynamic pressure (x–r surface).
    (c–d) Radial particle displacement (min–max and average).
    (e–f) Particle displacement fields (x–r surfaces).} 
    \label{fig:main_figure}
\end{figure}

\section{Results}\label{sec:results}

\begin{table}[b]
	\noindent\parbox{\columnwidth}{\caption{Electro-chemical, mechanical, and geometrical parameters.}\label{tab:ssbpar}}
    \resizebox{\columnwidth}{!}{
   	\centering
	\begin{tabular}{l c c c}
    \toprule
		\textbf{Symbol} & \textbf{Negative electrode} & \textbf{Positive electrode} & \textbf{Unit} \\
		\midrule
		$D_{\mathrm{LiS-S}}$   & $3.3\times10^{-14}$ & $4.0\times10^{-15}$ & $\mathrm{m^2\,s^{-1}}$ \\
		$\Omega$     & $3.1\times10^{-6}$  & $1.25\times10^{-6}$ & $\mathrm{m^3\,mol^{-1}}$ \\
		$L$                    & $66.88$ & $59.34$ & $\mathrm{\mu m}$ \\
        \midrule
		$E$                       & $1.0\times10^{10}$ & $1.0\times10^{10}$ & $\mathrm{Pa}$ \\
		$\nu$                     & $0.3$ & $0.3$ & $-$ \\
        \midrule
		$A_{\mathrm{el}}$      & \multicolumn{2}{c}{$0.1304$} & m$^2$ \\
		$V_{\min}$             & \multicolumn{2}{c}{$2.5$} & V \\
        $V_{\max}$             & \multicolumn{2}{c}{$4.2$} & V \\
		\bottomrule
	\end{tabular}
    }
    
\end{table}

\begin{figure}[t]
	\centering
	\includegraphics[width=0.75\linewidth]{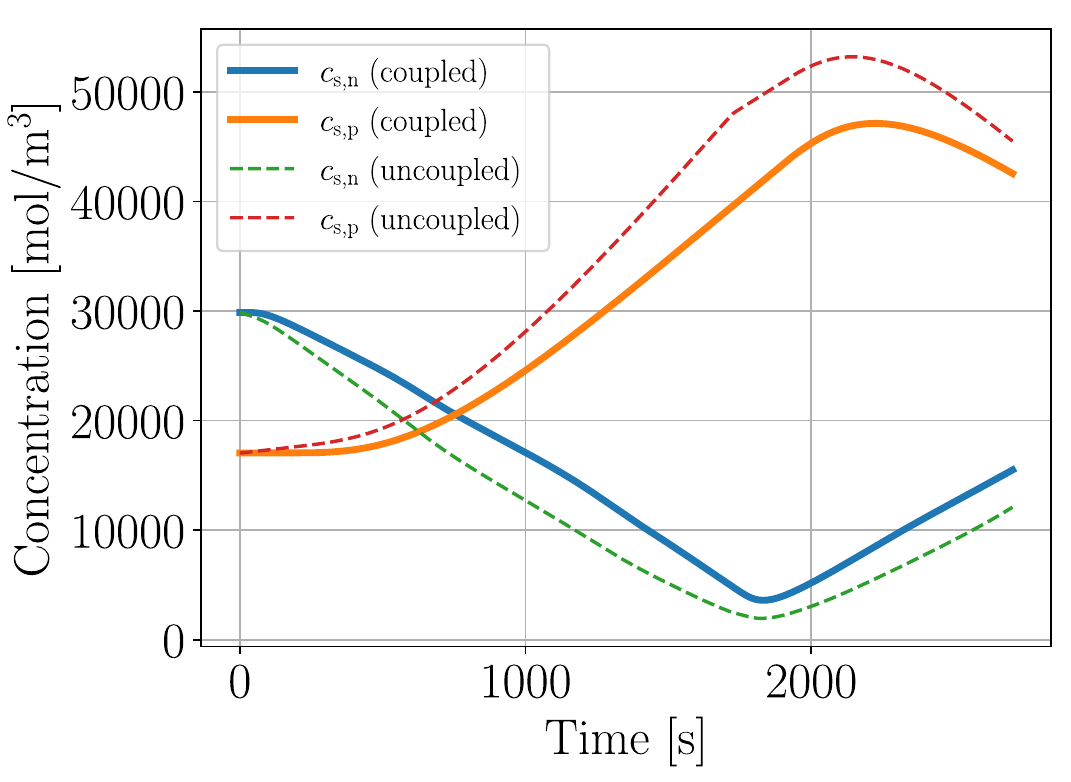}
    \vspace{-1em}
    \caption{Comparison of the concentration profiles for the case with and without intercalation stress coupling.}
	\label{fig:Concentration}
\end{figure}

In this section, the proposed model is evaluated through a PyBaMM simulation consisting of a 2C discharge followed by a 2C charge.
The simulation relies on parameter values from the literature, adapted to represent a solid state battery. The modified parameters are summarized in Table~\ref{tab:ssbpar}, while other parameters, including quantities such as active material volume fractions, electrodes porosity, and particle sizes, refer to \cite{Chen2020Parameterization}.
During discharge, lithium de-intercalates from the active material particles in the negative electrode, causing them to contract, while it intercalates into the active material particles in the positive electrode, producing expansion. 
The resulting particle deformation exhibits a linear dependence on the radial coordinate, as its gradient is directly related to the pressure field.
The variations observed in Fig.~\ref{fig:main_figure} are significantly smaller in the metal-oxide active material than in the graphite, which can be attributed to the different partial molar volume and is consistent with trends reported in the literature.
For the same rationale, the positive active-material particles displacement across the electrode thickness is negligible relative to that along the particle radius, whereas in the negative active-material particles exhibit a mild but non-negligible gradient across the electrode thickness of approximately 1.7\%.
The difference in concentration between the coupled and uncoupled cases is shown in Fig.~\ref{fig:Concentration}. Intercalation-induced stress opposes concentration gradients within the particle, consistent with prior studies~\citep{Ai2020StressInhomogeneity,Li2017SPMStressDiffusion}. 
Compressive stress slows lithiation and reduces effective capacity, as compressed regions are energetically unfavorable for further insertion and stress gradients drive lithium toward less-compressed regions. During delithiation, the same mechanism mitigates gradient formation, resulting in less pronounced surface depletion and a more uniform bulk response.

\begin{figure}[t]
	\centering
	\includegraphics[width=\linewidth]{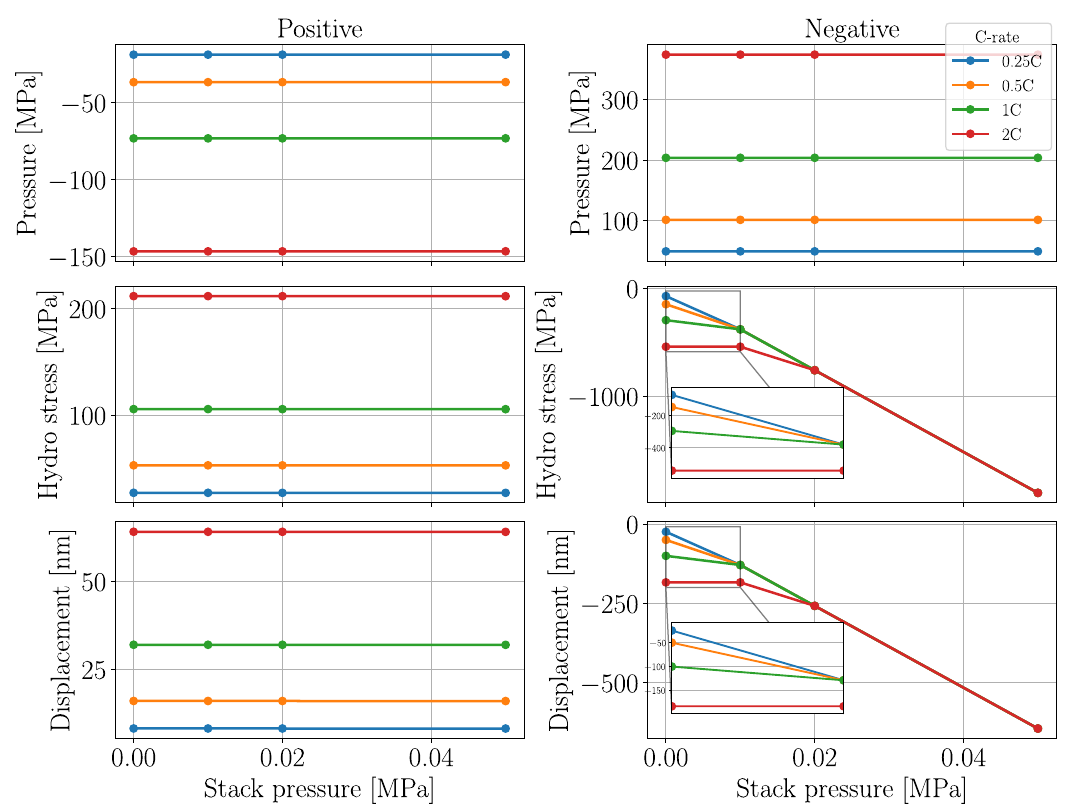}
	\vspace{-1em}
    \caption{Maximum magnitude of particle pressure, hydrostatic stress, and displacement in the positive and negative electrodes as a function of stack pressure for different C-rates.}
	\label{fig:pressure_c_rates}
\end{figure}

The effect of C-rate and stack pressure on thermodynamic pressure, hydrostatic stress, and displacement is displayed in Fig.~\ref{fig:pressure_c_rates}.
The results obtained by using the integrated solid-mechanics formulation are consistent with the literature.
According to \citep{Verma2024MechanicsElectrochemistryGraphite}, the stress magnitude in graphite depends strongly on the charge/discharge rate, increasing from about 5 MPa at C/10 to about 400 MPa at 6C under traction-free conditions.
For metal oxides particles, stresses are typically in the tens to low hundreds of MPa, with local hotspots reaching about 100 MPa in small regions. 
In another study, \citep{Pandurangi2023NMC811ChemoMechanical} reported peak tensile stresses of 230--350 MPa for a 2~$\mu$m NMC particle at 4C. The same study also showed that the highest stresses concentrate near grain boundaries, in agreement with our results.
The impact of C-rate is the dominant effect in the cathode, while the effect of externally applied pressure is almost negligible.
Furthermore, the anode response to externally applied pressure is stronger, due to a larger solid binary diffusivity, overpowering the effect of discharge-induced swelling at high C-rates.

\begin{figure}[t]
	\centering
	\includegraphics[width=\columnwidth]{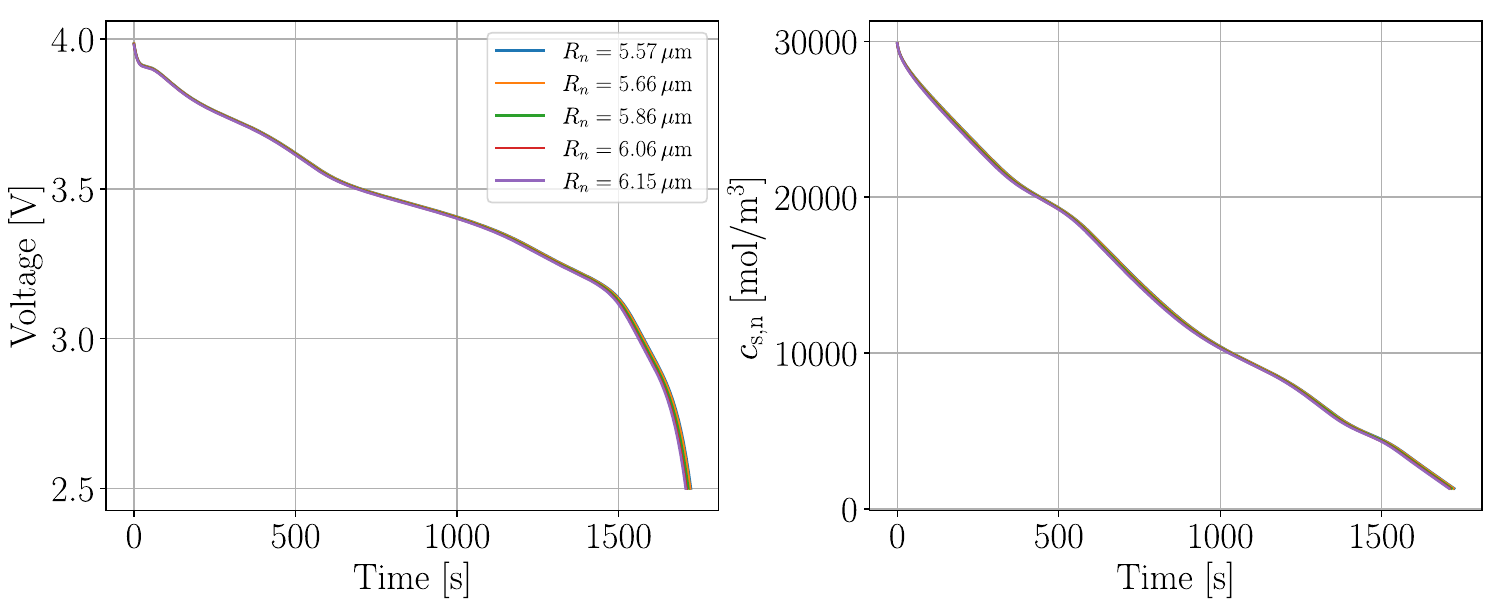}
    \vspace{-2em}
	\caption{Sensitivity analysis of the effects of the negative electrode active material particles' size on voltage and concentration.}
	\label{fig:Sensitivity}
\end{figure}

Finally, the sensitivity analysis in Fig.~\ref{fig:Sensitivity} shows that radius perturbations up to 10\% cause less than 0.1\% variation in cell voltage and concentration.
Therefore, assuming a constant particle radius in \eqref{eq:displacement_general} is a reasonable engineering approximation for solid-state batteries with NMC-based cathodes, which exhibit limited volume changes during (de-)lithiation~\citep{Kondrakov2017Anisotropic}. While this assumption is still suitable for mild-strain materials such as graphite, highly deformable materials like silicon may require a fully coupled moving-boundary diffusion-mechanics formulation. 





\section{Conclusions}\label{sec:conclusions}

This paper presented an integrated electro-chemo-mechanical framework for solid-state batteries that combines particle-scale solid mechanics with the mechanical response of thick electrodes.
Unlike approaches in which particle deformation is treated in isolation, the proposed formulation accounts for the fact that mechanical state of the active particles is influenced not only by local lithiation and delithiation, but also by the surrounding electrode and by externally applied pressure.
In this way, the framework provides a consistent description of how particle mechanics and electrode-level boundary conditions interact within a single simulation environment.
To make this framework numerically tractable, the particle volume change is retained in the solid-mechanics formulation, while a constant particle radius is assumed in the molar-flux term of Fick's law.
This approximation avoids the moving-boundary problem and the associated poorly conditioned algebraic equations of a fully coupled diffusion--mechanics formulation, while preserving the main coupling between concentration, stress, pressure, and deformation.
The peak hydrostatic stresses varies approximately by 200 M$Pa$ in the positive electrode and 500 M$Pa$ in the negative electrode during a 2C discharge.
The corresponding displacements at the particles surface attain 75 n$m$ in the positive electrode, exhibiting a linear radial gradient and remaining nearly uniform across the electrode thickness.
At the same time, the negative electrode shows a mild but non-negligible gradient across the electrode thickness of approximately 1.7\% and a larger surface displacements of 177 n$m$.
Nonetheless, the spatial averages are significantly lower, approximately 40 n$m$ in the positive electrode and 90 n$m$ in the negative electrode.
Discharge-induced swelling dominates the cathode's mechanical response, with stack pressure influence being almost negligible in the analyzed range (0-50 kPa). The anode demonstrates an overall stronger response due to its larger partial molar volume, yet its higher solid binary diffusivity causes high stack pressures values to overpower the effect of C-rate.
Our sensitivity analysis reveals that changes in the negative particle of 10\% lead to variations in cell voltage of less than 0.1\%, confirming that the framework is still suitable for graphite anodes.
Overall, these results are consistent with the expected mechanical response of solid-state cells under high-rate cycling conditions.
Future extensions of this research include benchmarking the model against a fully coupled moving-boundary formulation, a high-fidelity models, and experimental data, thereby complementing the current sensitivity analysis and comparisons with the literature.
Further developments could incorporate additional mechanically coupled phenomena relevant to lithium-based batteries, including interphase formation, lithium plating, and multilayer effects.


\bibliography{Bibliography.bib}
\raggedbottom
\end{document}